\documentclass[a4paper,11pt]{article}
\usepackage{jinstpub} % for details on the use of the package, please see the JINST-author-manual
\usepackage{lineno}
\usepackage{subcaption}
\usepackage{graphicx}
\usepackage{siunitx}
\DeclareSIUnit{\bit}{b}
\usepackage{xcolor}

\title{\boldmath Multi-Gbps Wafer-Level QC for ALICE ITS3 MOSAIX and ePIC SVT LAS}

\collaboration[c]{\\on behalf of the ALICE and ePIC collaborations}

\author[a]{S. Caregari,}
\author[a]{I.A. Cali,}
\author[a]{G.H. Eberwein,}
\author[a]{G.M. Innocenti}

\affiliation[a]{Massachusetts Institute of Technology, USA}

\emailAdd{stefcare@mit.edu}

\abstract{
Pixel detectors for next-generation high-energy physics experiments are expected to operate at increasingly high data rates. The MOnolithic Stitched Active pIXel (MOSAIX), a Monolithic Active Pixel Sensor (MAPS) developed for the ALICE Inner Tracking System 3 (ITS3) at CERN and adopted by the ePIC Silicon Vertex Tracker (SVT) at Brookhaven National Laboratory (BNL), integrates serializers operating at \SI{5.12}{\giga\bit\per\second} and \SI{10.24}{\giga\bit\per\second}. For large-scale systems such as the ePIC SVT, requiring approximately 100 wafers of MOSAIX and 300 wafers of a MOSAIX-derived Large Area Sensor (LAS), comprehensive wafer level production quality control (QC) is essential. Wafer level testing in high-energy physics traditionally relies on cantilever probe cards, limited to a few hundred MHz, preventing the validation of the high-speed links before assembly. Building on previous work on vertical probing, this work presents a dedicated modular vertical probe card for MOSAIX, combined with a high-speed interconnect chain towards the readout FPGA and designed to support the simultaneous testing of up to three devices. An open eye diagram is measured on-wafer at \SI{10.24}{\giga\bit\per\second}, consistent with signal integrity simulations of the full interconnect chain. Bit Error Rate (BER) measurements are performed on more than 2600 serializer links across 21 wafers, with the testing setup supporting BER levels below $10^{-13}$. Moreover, the pixel matrix is read out through the high-speed links using digital and analog scans, enabling non-destructive wafer level verification of MAPS functionality at Gb/s rates, and reducing the full matrix scan time by up to a factor of 25. Finally, preliminary estimates show that combining vertical probing with simultaneous probing of both sensor end-caps, parallel testing and automated wafer loading could reduce the production QC time of the ePIC SVT from \textasciitilde 840 days with cantilever probing to below 90 days.
}

\notoc

\newlength{\figrowh}
\begin{document}
\maketitle
\flushbottom

\newpage

\section{Introduction}\label{sec:Introduction}

\noindent
Monolithic Active Pixel Sensors (MAPS) are a key technology for next-generation tracking detectors in High Energy Physics (HEP), combining the sensitive silicon pixels and the readout circuitry within a single Application Specific Integrated Circuit (ASIC)~\cite{maps}. This approach reduces the number of interconnections and minimizes the detector material budget. To meet the requirements of future experiments, such sensors must also sustain increasingly high data throughput, making multi Gb/s serial links essential to transfer the large data volumes generated by the pixel matrix while limiting the number of off-detector connections.
\\
An example is MOSAIX, the MAPS developed for the ALICE Inner Tracking System 3 (ITS3) at the CERN Large Hadron Collider (LHC)~\cite{its3, mosaix_1, mosaix_3} and adopted by the Silicon Vertex Tracker (SVT) of the ePIC experiment at Brookhaven National Laboratory (BNL)~\cite{svt_1, svt_3, svt_2} , integrating serializers operating at \SI{5.12}{\giga\bit\per\second} and \SI{10.24}{\giga\bit\per\second}. The complexity and production scale of such devices, however, pose significant challenges for their characterization and production Quality Control (QC). In particular, comprehensive functional verification and performance evaluation should be performed before the sensors are integrated into detector assemblies, both to avoid the cost of assembling defective devices and to ensure that the high-speed readout interfaces meet their performance requirements. This is especially relevant for the ePIC SVT, whose production will require the equivalent of approximately 100 wafers of MOSAIX and 300 wafers of a MOSAIX-derived Large Area Sensor (LAS).
\\
Traditionally, the full characterization of MAPS in HEP is performed on carrier boards, where the sensor is glued and wirebonded. While this enables full functionality testing coverage, it is time consuming, introduces additional handling steps and, most importantly, the characterized devices cannot be installed on detector afterwards. As a consequence, it is typically limited to a small sample of devices. Wafer level probing, enabling electrical testing before and after thinning and dicing, before assembly, is instead employed for production QC and to collect statistics over large numbers of devices. However, the cantilever probe cards commonly employed in HEP are generally limited to frequencies of a few hundred MHz, since their long probes introduce parasitic inductances above \SI{10}{\nano\henry}, compromising signal integrity at multi Gb/s data rates. As a result, wafer level testing has so far been restricted to a subset of the device functionality, excluding the high-speed interfaces. Vertical probe cards overcome this limitation by employing much shorter probes with parasitic inductances of \textasciitilde\SI{2}{\nano\henry}, supporting bandwidths exceeding \SI{40}{\giga\hertz}~\cite{vertical}. This allows to achieve on-wafer the same electrical test coverage obtained on carrier boards, while extending it to statistics over a large number of devices. Previous work~\cite{twepp25} demonstrated the feasibility of this technology on NKF7~\cite{nkf7}, a standalone \SI{10.24}{\giga\bit\per\second} serializer prototype developed in the same technology node as MOSAIX.
The present work extends this approach to MOSAIX itself. A dedicated modular vertical probe card is presented, combined with a high-speed interconnect chain linking the device under test to the readout electronics. Signal integrity is investigated by comparing simulated and measured eye diagrams. Bit Error Rate (BER) measurements on all serializers are measured successfully across 21 wafers. Analog and digital scans of the pixel matrix are exercised and read out through the high-speed links. These results demonstrate for the first time non-destructive wafer level characterization of a MAPS at data rates up to \SI{10.24}{\giga\bit\per\second}. Finally, the modular architecture of the probe card design supporting multi-point probing of up to three devices in parallel is considered for maximizing the QC throughput.

%\newpage

\section{MOSAIX and its embedded GWT-PSI serializer}\label{sec:mosaix}

\noindent
MOSAIX is a stitched sensor composed of a Left End-Cap (LEC), 12 Repeated Sensor Units (RSUs) and a Right End-Cap (REC). The LEC hosts most of the digital circuitry and all the interfaces, while the RSUs host the pixel matrix, each of them subdivided into 12 tiles for a total of 144 tiles per sensor. The REC hosts additional power pads, allowing the sensor to be powered from both sides, necessary to ensure the parallel operation of all tiles.
\\
The LEC embeds eight Gigabit Wireline Transmitter Power Supply Immune (GWT-PSI) serializers, an evolution of NKF7, whose differential output links can be configured to operate either at \SI{5.12}{\giga\bit\per\second} or at \SI{10.24}{\giga\bit\per\second} to read out the pixel matrix data. Moreover, each GWT-PSI includes an internal Pseudo-Random Binary Sequence (PRBS) generator (PRBS7 or PRBS31), enabling the standalone characterization of the links. While the setup presented in Section~\ref{sec:setup} has been employed for the full characterization of the MOSAIX wafers, this work focuses on the results achieved for the GWT-PSI high-speed links and on their use for pixel matrix readout.

\section{A modular vertical probe card for multi Gb/s MOSAIX testing}\label{sec:setup}

\begin{figure}[h!]
\centering
% All three panels share the same height; subfigure widths follow the image aspect ratios (0.667, 1.074, 1.333)
\setlength{\figrowh}{0.285\textwidth}
\begin{subfigure}[b]{0.19\textwidth}
    \centering
    \includegraphics[height=\figrowh]{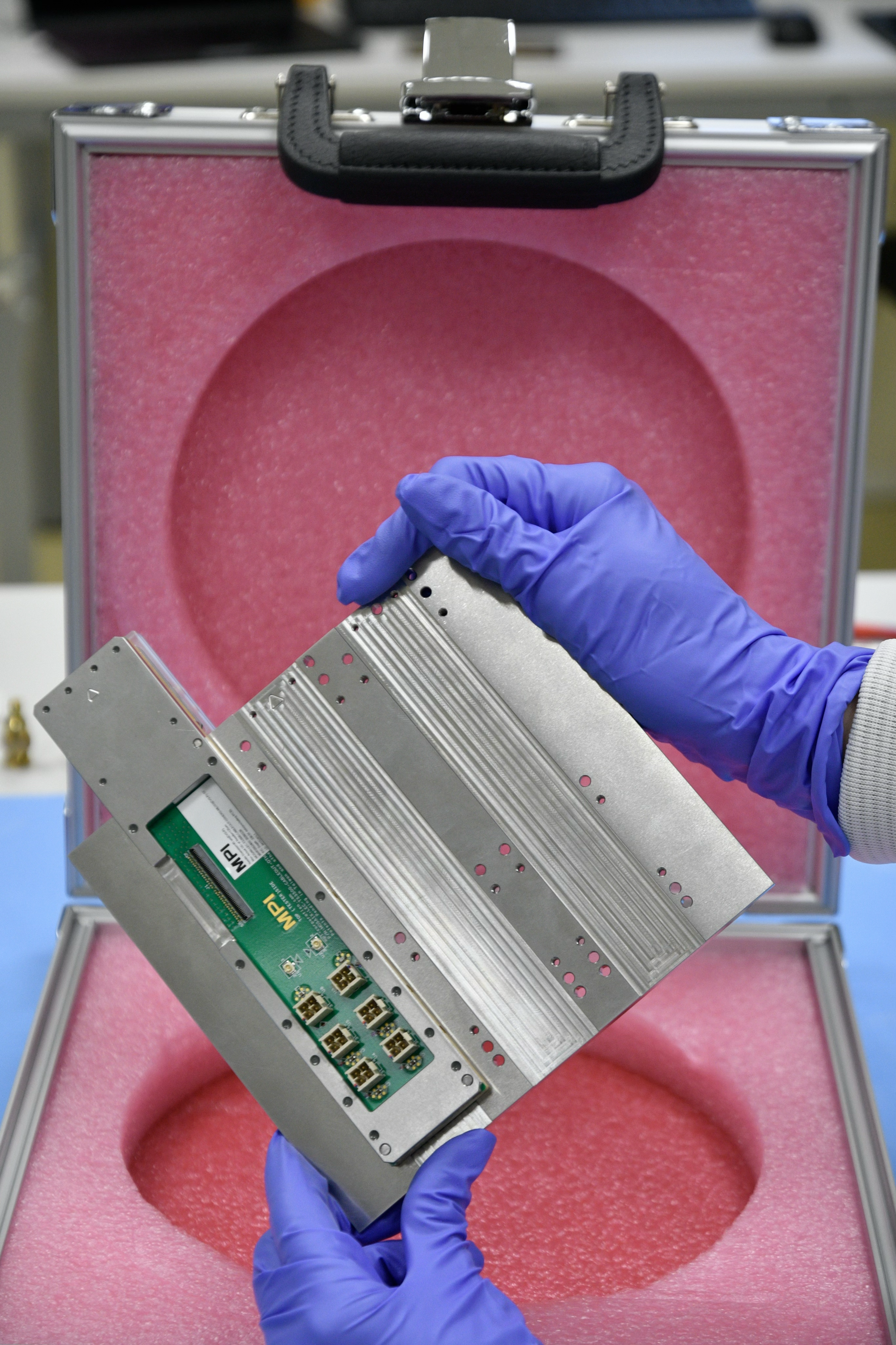}
    \caption{}
    \label{fig:probecard}
\end{subfigure}
\hfill
\begin{subfigure}[b]{0.39\textwidth}
    \centering
    \includegraphics[height=\figrowh]{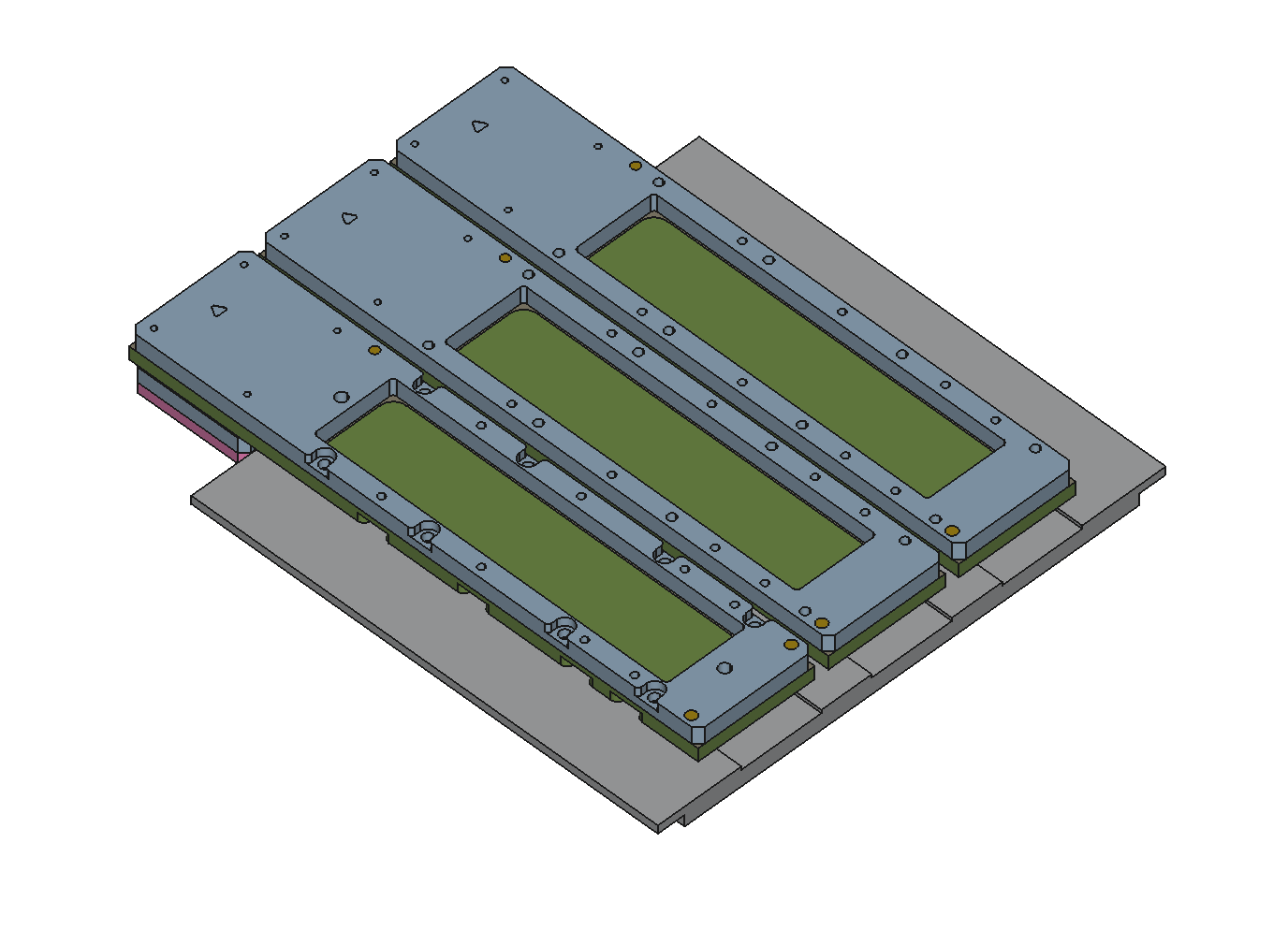}
    \caption{}
    \label{fig:carrierplate}
\end{subfigure}
\hfill
\begin{subfigure}[b]{0.38\textwidth}
    \centering
    \includegraphics[height=\figrowh]{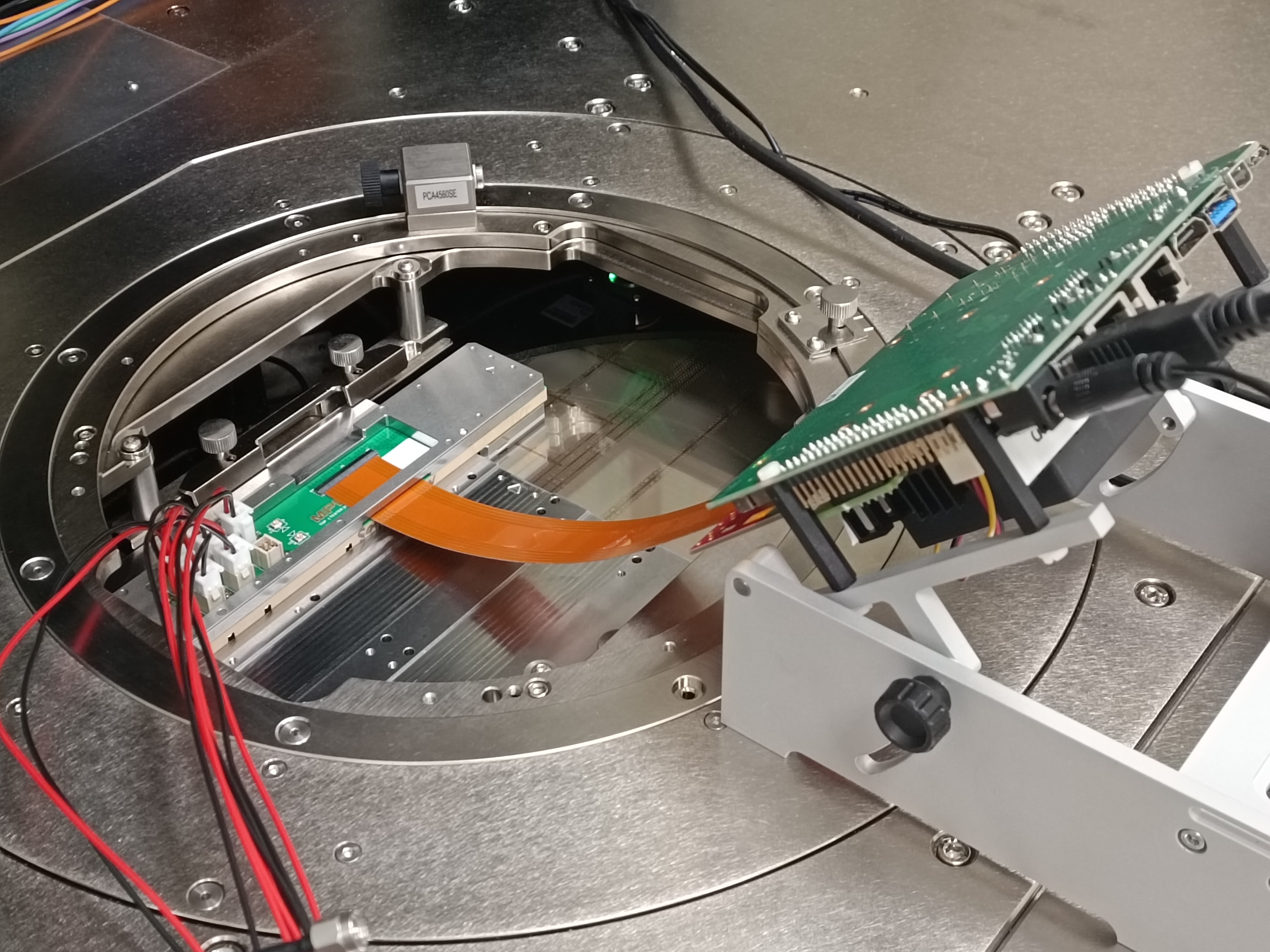}
    \caption{}
    \label{fig:fpc}
\end{subfigure}
\caption{(a) Vertical probe card developed for MOSAIX testing, (b) modular carrier plate concept enabling parallel testing of up to three devices, (c) probe card and \SI{19}{\centi\meter} FPC connecting to the FPGA.}
\label{fig:setup}
\end{figure}

\noindent
In previous work~\cite{twepp25}, an MPI TS3500-SE probe station~\cite{MPI_TS3500} equipped with a vertical probe card was successfully employed to measure \SI{10.24}{\giga\bit\per\second} output signals from NKF7 directly on-wafer. Building on these results, a new vertical probe card dedicated to MOSAIX, shown in Figure~\ref{fig:probecard}, has been designed and produced in collaboration between the MIT PixEl$\varphi$ Lab~\cite{Pixel_lab} and MPI Corporation~\cite{MPI}. The probe card relies on state-of-the-art industrial technology, featuring optimized vertical needles contacting the LEC pads, an 18-layer high-speed Multi-Layer-Organic (MLO) space transformer~\cite{mlo} and a 34-layer high-speed PCB. The probe card is then connected to the back-end Field Programmable Gate Array (FPGA) through a \SI{19}{\centi\meter} custom Flexible Printed Circuit (FPC), as shown in Figure~\ref{fig:fpc}.
\\
The design concept of the probe card is based on a modular architecture. Each probe card block is installed on a carrier plate featuring multiple mounting points, so that the same block design can populate several slots (up to three in the current configuration) to test multiple devices in parallel, as depicted in Figure~\ref{fig:carrierplate}. The key advantage of this approach lies in its flexibility: in case of a different wafer floorplan, as for future MOSAIX submissions or for the LAS, the same probe card blocks can be reused in a parallel configuration by simply redesigning the carrier plate and its mounting points. This minimizes the cost of the testing hardware, while at the same time maximizing the QC throughput.

\section{Experimental results: high-speed wafer level testing of MOSAIX}\label{sec:Results}

\subsection{Signal integrity: eye diagram simulations and measurements}\label{sec:eye}

\begin{figure}[h!]
\centering
\begin{subfigure}[b]{0.32\textwidth}
    \centering
    \includegraphics[width=\linewidth]{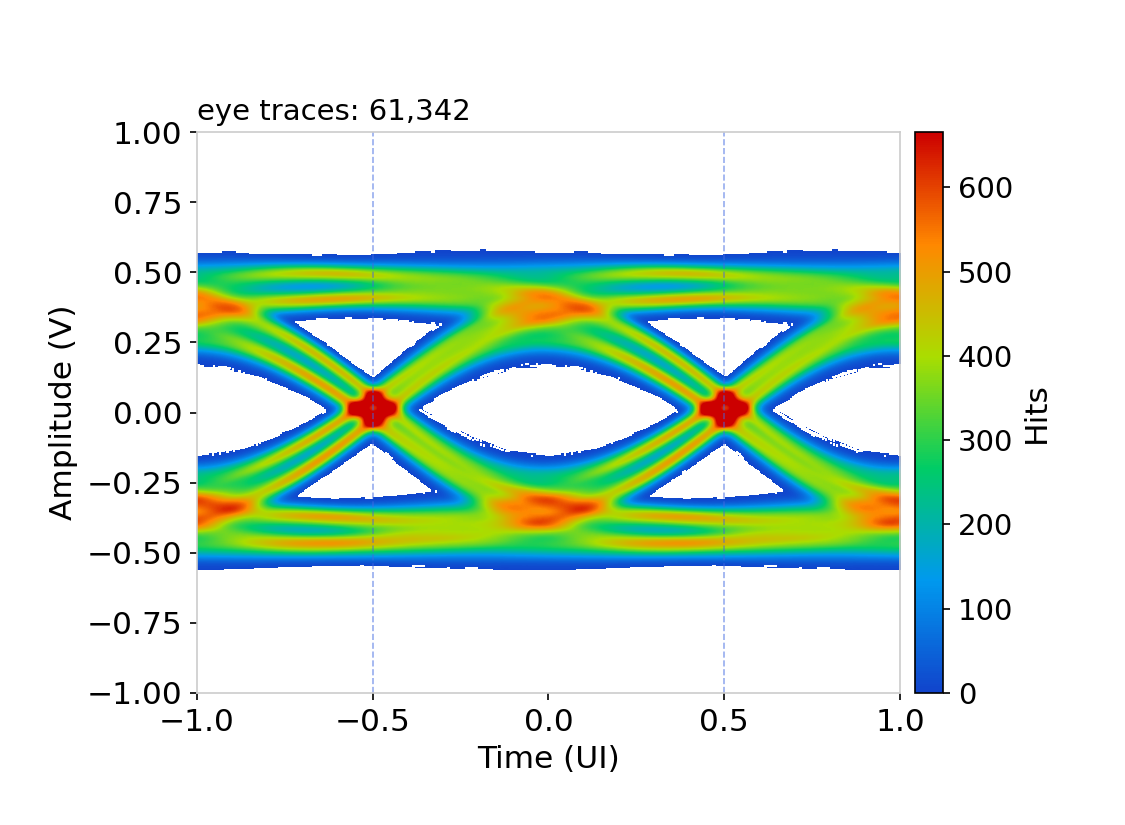}
    \caption{}
    \label{fig:eyesim}
\end{subfigure}
\hfill
\begin{subfigure}[b]{0.32\textwidth}
    \centering
    \includegraphics[width=\linewidth]{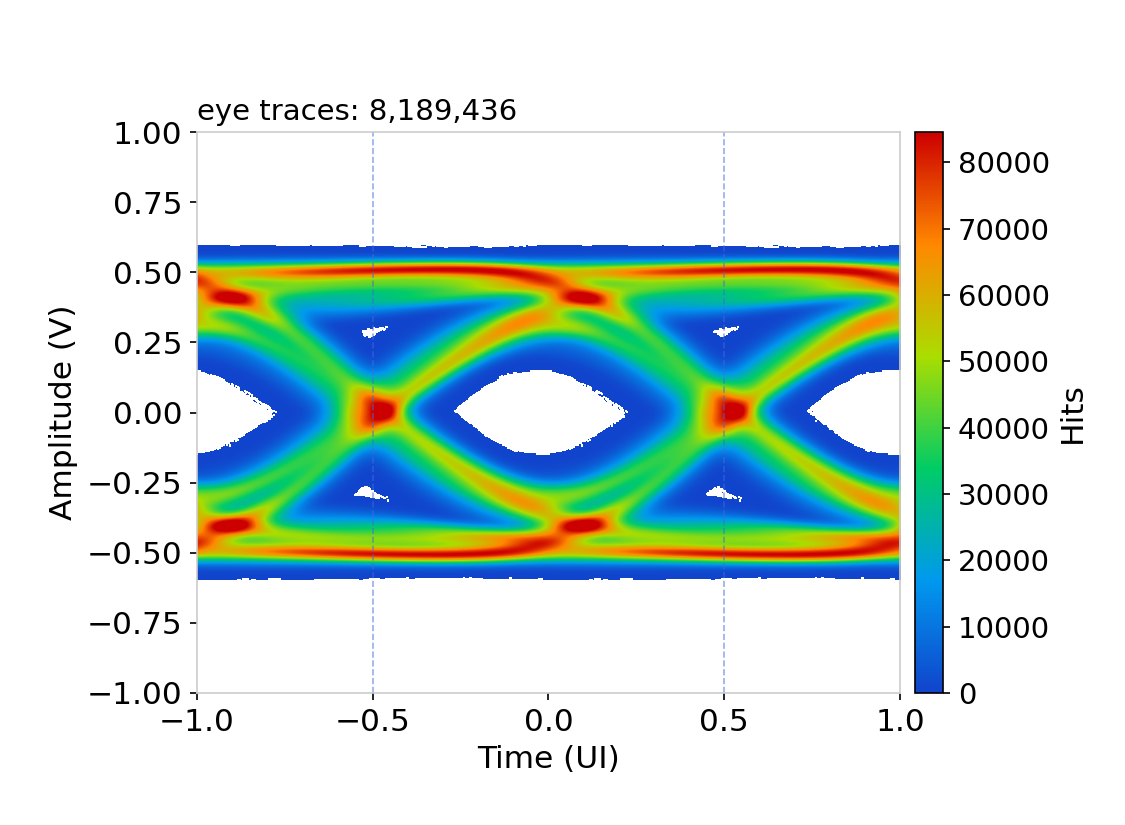}
    \caption{}
    \label{fig:eyemeas}
\end{subfigure}
\hfill
\begin{subfigure}[b]{0.32\textwidth}
    \centering
    \includegraphics[width=\linewidth]{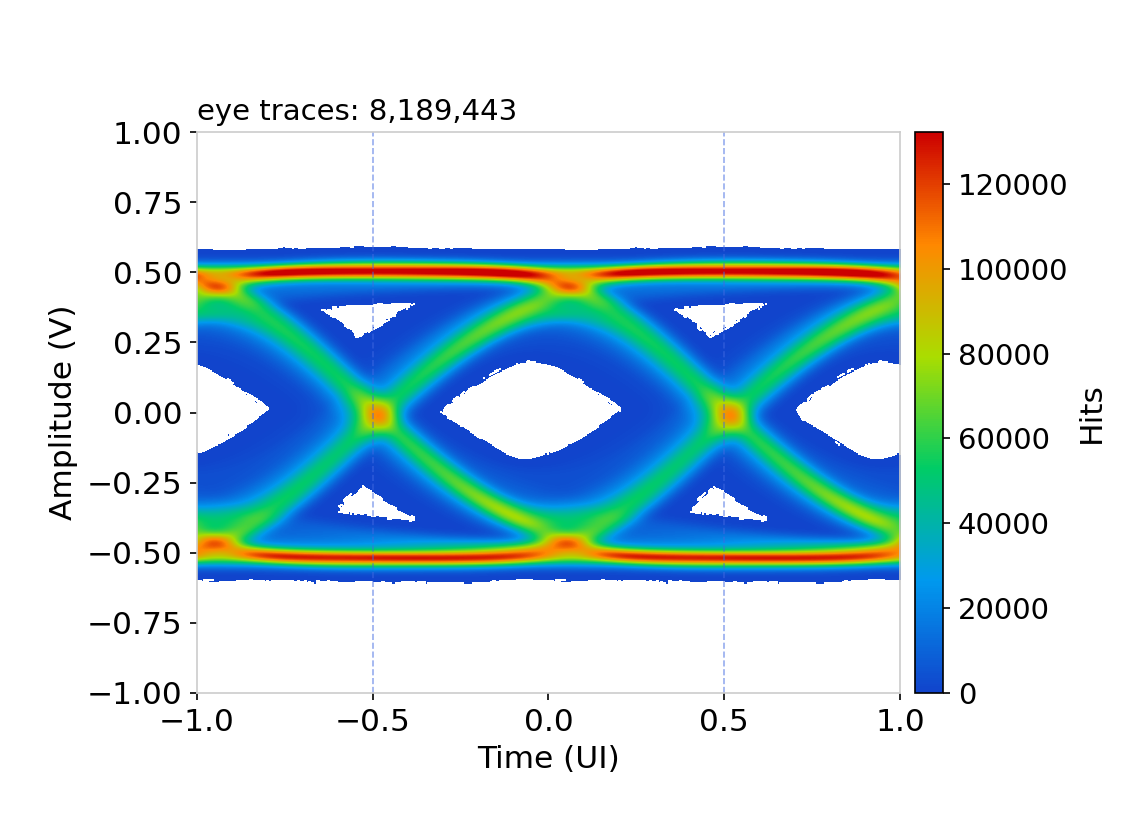}
    \caption{}
    \label{fig:eyemeascarrier}
\end{subfigure}
\caption{Eye diagrams at \SI{10.24}{\giga\bit\per\second}: (a) simulated with an ideal PRBS generator, (b) measured on wafer prober, (c) measured on a carrier board.}
\label{fig:eyediagrams}
\end{figure}

\noindent
The full readout chain of the testing setup includes not only the probe card itself (needles, MLO and PCB), but also the FPC connecting it to the FPGA. For eye diagram measurements, the chain is further extended by a breakout board and \SI{1}{\meter} high-speed cables connecting the links to a LeCroy LabMaster 10Zi-A oscilloscope with \SI{36}{\giga\hertz} bandwidth. These interconnects introduce attenuation and reflections on the signal. To evaluate their impact, the full interconnect chain, from the needles to the oscilloscope, was simulated with the high-frequency structure simulator (HFSS) solver within Ansys SIwave~\cite{SIwave} to extract its S-parameter models. The resulting insertion loss is below \SI{6}{\decibel} at \SI{5.12}{\giga\hertz}, the Nyquist frequency of the \SI{10.24}{\giga\bit\per\second} signal. The extracted models were then included in a transient simulation driven by an ideal PRBS generator at \SI{10.24}{\giga\bit\per\second}, and the resulting waveform was used to build the eye diagram shown in Figure~\ref{fig:eyesim}.
The eye diagram measured on-wafer at \SI{10.24}{\giga\bit\per\second} is shown in Figure~\ref{fig:eyemeas}. The eye is wide open and consistent with the simulation, although the latter includes only an ideal model of the PRBS generator, therefore not accounting for the non-idealities of the real transmitter. This result not only confirms the signal quality achieved with the testing setup, but also validates the simulation model as a valuable tool for the future optimization of the testing hardware. On top of this, in Figure~\ref{fig:eyemeascarrier} is shown a comparable eye measured with a MOSAIX glued and wirebonded on a carrier card.

\subsection{Wafer level bit error rate characterization}\label{sec:ber}

\noindent
In addition to the eye diagrams measured on the oscilloscope to verify the signal quality, the on-sensor PRBS generator allows to measure the BER of the transmitted sequence directly on the testing FPGA. Within the wafer testing campaign, 21 wafers have been characterized, for a total of 326 devices and 2608 high-speed links. Each link has been tested with a \SI{5}{\second} long PRBS31 sequence at both \SI{5.12}{\giga\bit\per\second} and \SI{10.24}{\giga\bit\per\second}, where zero errors correspond to BER $< 1.2\times10^{-10}$ and BER $< 6\times10^{-11}$ at 95\% Confidence Level (CL), respectively. At \SI{5.12}{\giga\bit\per\second}, 99.5\% of the 2608 links completing the test sequence show zero errors, while at \SI{10.24}{\giga\bit\per\second} 93.7\% of the links show zero errors.
Moreover, longer tests (up to \SI{3000}{\second}) were performed on randomly selected MOSAIX devices, achieving zero errors on all eight serializers, down to BER $< 10^{-13}$ at 95\% CL, demonstrating that the testing setup itself supports BER levels below $10^{-13}$ on all channels. Lower BER levels have not been exercised yet due to testing time limitations.

\subsection{Pixel matrix readout through the high-speed links}\label{sec:scans}

\noindent
Given the signal quality and the consistent BER results obtained, the high-speed links have been used not only to transmit the internally generated PRBS for serializer characterization, but also to exercise the final detector readout logic, outputting tile data from the pixel matrix.
\\
MOSAIX offers two options to read out the tile data. In the first one, a testing mode, each tile is read out serially, one after the other, through the \SI{160}{\mega\bit\per\second} low-speed links: this is the operation mode compatible with a traditional cantilever wafer probing setup. In the final detector data from up to 24 tiles are aggregated in a single high-speed link at \SI{5.12}{\giga\bit\per\second}, or up to 48 tiles at \SI{10.24}{\giga\bit\per\second}. Therefore, the full MOSAIX matrix of 144 tiles is read out in parallel through either six links at \SI{5.12}{\giga\bit\per\second} each or three links at \SI{10.24}{\giga\bit\per\second} each. Two types of pixel matrix scans were exercised: digital and analog pulsing. All 144 tiles of MOSAIX were successfully read out in serial low-speed mode and up to 12 tiles were read out in parallel high-speed mode.
\\
While the measured testing time for the serial readout increases significantly with the number of tiles, the parallel readout is expected to be largely independent of it. This highlights two main advantages of high-speed vertical probing: the full detector readout logic is exercised at wafer level, and the testing time required for production QC is significantly reduced. As summarized in Table~\ref{tab:testtime}, the measured parallel readout of 12 tiles is about twice as fast as the serial one, and the readout of all 144 tiles is expected to be 25 times faster.

\begin{table}[h!]
\centering
\caption{Measured and expected pixel matrix scan times for serial low-speed (LS) and parallel high-speed (HS) readout.}
\label{tab:testtime}
\begin{tabular}{lcccc}
\hline
 & \multicolumn{2}{c}{MOSAIX (12 tiles)} & \multicolumn{2}{c}{MOSAIX (144 tiles)} \\
Scan & Serial LS & Parallel HS & Serial LS & Parallel HS \\
 & (measured) & (measured) & (measured) & (expected) \\
\hline
Analog  & \SI{107}{\second} & \SI{44}{\second} & \SI{21.8}{\minute} & \textasciitilde\SI{44}{\second} \\
Digital & \SI{45}{\second}  & \SI{31}{\second} & \SI{9.6}{\minute}  & \textasciitilde\SI{31}{\second} \\
\hline
\end{tabular}
\end{table}

\section{Prober upgrade towards full MOSAIX and LAS production testing}\label{sec:upgrade}

\noindent
At present, the high-speed readout of 144 tiles in parallel has not yet been exercised in measurement. Operating the full sensor requires powering it from both the LEC and REC sides, since powering from the LEC only results in excessive voltage drops along the sensor~\cite{mosaix_2}, while the current probe card only contacts the LEC. A fully custom upgrade of the probe station was recently installed, envisaged by the MIT PixEl$\varphi$ Lab and co-designed in collaboration with MPI. The system now allows the installation of multiple probe card holders, allowing simultaneous probing of the LEC and REC, thus enabling the full operation and readout of MOSAIX and LAS during production QC. Moreover, a custom x-y-z, stage enables the installation of additional instrumentation on top of the fully exposed sensor area, such as a laser or radioactive sources, all embedded in a dark box enabling pixel matrix characterization.

\section{Conclusions and Outlook} \label{sec:Conclusion}

\noindent
This work extends vertical wafer probing, previously demonstrated on the NKF7 standalone serializer, to the comprehensive wafer level characterization of MOSAIX, the MAPS developed for ALICE ITS3 and adopted by the ePIC SVT, focusing on high-speed readout.
\\
The measurements show an open eye diagram at \SI{10.24}{\giga\bit\per\second}, consistent with signal integrity simulations of the full interconnect chain, and comparable to what is achieved on a wirebonded device on carrier board. BER measurements on more than 2600 links across 21 wafers demonstrated the feasibility of testing high-speed serializers before assembly, deriving wafer level yield figures, with the testing setup supporting BER levels below $10^{-13}$. Ultimately, the pixel matrix of MOSAIX has been successfully read out through the high-speed links using digital and analog scans on up to 12 tiles in parallel, exercising a close to final detector readout logic for the first time on-wafer, in a non-destructive way and matching the electrical test coverage of conventional carrier board characterization.
\\
Testing at full data rate allows to scan the full pixel matrix of MOSAIX up to \textasciitilde 25 times faster than with serial low-speed readout. Preliminary estimates for the ePIC SVT show that the production QC time could be reduced from \textasciitilde 840 days with cantilever probing, which would moreover not allow to validate the \SI{10.24}{\giga\bit\per\second} serializers, to \textasciitilde 490 days with vertical LEC and REC probing, \textasciitilde 260 days with multi-point parallel probing, and below 90 days when adding automated wafer loading.
\\
Following the recent dual probe card upgrade of the probe station, work is ongoing to exercise the parallel high-speed readout of full MOSAIX and LAS devices, powered from both sides as in the final detector. Another goal is to take MAPS production testing one step further than what is currently achieved: combining on-wafer serializer characterization at \SI{10.24}{\giga\bit\per\second}, detector-like operation of the full readout chain and pixel characterization with laser and radioactive sources, all within a single non-destructive wafer level QC workflow.

% Bibliography

%% [A] Recommended: using JHEP.bst file
%% \bibliographystyle{JHEP}
%% \bibliography{biblio.bib}

%% or
%% [B] Manual formatting (see below)
%% (i) We suggest to always provide author, title and journal data or doi:
%% in short all the informations that clearly identify a document.
%% (ii) please avoid comments such as "For a review'', "For some examples",
%% "and references therein" or move them in the text. In general, please leave only references in the bibliography and move all
%% accessory text in footnotes.
%% (iii) Also, please have only one work for each \bibitem.

\newpage 

\bibliographystyle{JHEP}
\bibliography{biblio}

\end{document}